\RequirePackage{fix-cm}
\documentclass{jfm}
\usepackage{amsmath,amssymb,mathtools}
\usepackage{newtxtext,newtxmath}
\usepackage{graphicx}
\usepackage{siunitx}
\usepackage{booktabs}
\usepackage{xcolor}
\usepackage{natbib}
\usepackage{multirow}

\usepackage[hypertexnames=true,colorlinks=true,linkcolor=black,citecolor=black,urlcolor=black]{hyperref}
 
\usepackage{mathtools}

\newcommand{\bm}{\boldsymbol}
\renewcommand{\vec}{\bm}

\newcommand{\avg}[1]{\langle #1\rangle}
\newcommand{\dd}{\mathrm d}

\newcommand{\paperfig}[2][\linewidth]{%
  \IfFileExists{#2}{\includegraphics[width=#1]{#2}}{%
    \fbox{\parbox[c][0.16\textheight][c]{0.87\linewidth}{%
      \centering\footnotesize PENDING DNS FIGURE (replace PDF file):\par
      \texttt{\detokenize{#2}}}}}}
\usepackage{xcolor}
\usepackage[draft,commentmarkup=footnote]{changes}
\usepackage{rotating}

\setaddedmarkup{\textcolor{red}{#1}}

\shorttitle{Space–time correlations in homogeneous shear turbulence}
\shortauthor{L. Wang, Z. Meng and G. He}
\title{Mean shear shapes space–time correlations in homogeneous shear turbulence}
\author{Long Wang\aff{1,2}, Zhaoyuan Meng\aff{1},
Guowei He\aff{1,2}\corresp{\email{hgw@lnm.imech.ac.cn}}}
\affiliation{
\aff{1}The State Key Laboratory of Nonlinear Mechanics, Institute of Mechanics, Chinese Academy of Sciences, Beijing 100190, P. R. China
\aff{2}School of Engineering Sciences, University of Chinese Academy of Sciences, Beijing 100049, P. R. China
}
\begin{document}
\maketitle
\begin{abstract}
We investigate space--time velocity correlations in statistically stationary homogeneous shear turbulence using direct numerical simulation. An exact shear--Galilean mapping, verified numerically, demonstrates that the shear-normal position dependence of laboratory-frame two-time correlations results from deterministic mean-shear advection, which manifests as a Doppler shift in wavenumber--frequency space. In the local mean-flow frame, streamwise velocity autocorrelations exhibit approximate space--time similarity consistent with random sweeping, with the time lag mapping nearly linearly onto an equivalent equal-time streamwise separation. This similarity provides a basis for the elliptic approximation, which captures the principal features of all three velocity autocorrelations at streamwise separations using component-dependent effective decorrelation velocities. By contrast, the streamwise--shear-normal ($u$--$v$) cross-correlation retains temporal asymmetry after the removal of mean advection, revealing an intrinsic temporal ordering in the coupling between velocity components. These findings distinguish the kinematic effects of mean-shear advection from the dynamical features of turbulent decorrelation and intercomponent coupling, providing physical constraints for modelling two-time statistics in turbulent shear flows.
\end{abstract}


\section{Introduction}
\label{sec:intro}

Turbulent shear flows are ubiquitous in natural and engineering contexts
\citep{Stull1988,Vallis2017,Pope2000,Denton1993}, where mean shear drives
the production of turbulent kinetic energy and induces statistical
anisotropy
\citep{RogersMoin1987,HuntCarruthers1990,PumirShraiman1995}.
Two-point space--time velocity correlations characterise the evolution
of turbulent fluctuations: autocorrelations capture advection and
temporal decorrelation
\citep{ComteBellotCorrsin1971,HeJinYang2017}, while intercomponent
cross-correlations additionally quantify the statistical coupling
between distinct velocity components.
These statistics inform statistical modelling of velocity fluctuations
in atmospheric surface layers \citep{ZhangXieChenZheng2024},
spectral reconstruction and resolvent-based estimation
\citep{deKatGanapathisubramani2015,McKeonSharma2010,TowneLozanoDuranYang2020,WuHe2023Resolvent},
time-accurate large-eddy simulation
\citep{HeJinYang2017,YangLuoZhangZhangHe2026}
and generative modelling
\citep{CarboneWilczek2024,LiBiferaleBonaccorsoScarpoliniBuzzicotti2024}.

Homogeneous shear turbulence (HST) provides a canonical setting for
isolating the effects of uniform mean shear in the absence of solid
boundaries and mean-profile curvature
\citep{Rogallo1981,RogersMoin1987,SagautCambon2008PureShear}.
Its constant mean velocity gradient and spatially homogeneous
equal-time statistics make it an idealised model of shear-driven
motions in more complex flows, particularly in the logarithmic region
of wall-bounded turbulence \citep{SekimotoDongJimenez2016}.
Laboratory experiments have characterised Reynolds stresses and
two-point velocity correlations
\citep{ChampagneHarrisCorrsin1970,HarrisGrahamCorrsin1977,TavoularisKarnik1989},
while numerical simulations have examined spatial correlations and
coherent structures
\citep{Pumir1996,SekimotoDongJimenez2016,DongLozanoDuranSekimotoJimenez2017}.
In suitably configured finite computational domains, confinement of
the largest turbulent scales permits a statistically stationary
regime \citep{Pumir1996,SekimotoDongJimenez2016}.
Statistically stationary HST (SS-HST) thus provides a controlled
setting for extending these spatial descriptions to two-time
statistics.

The temporal evolution of Eulerian velocity correlations reflects
both mean advection and decorrelation induced by turbulent motions.
Taylor's hypothesis relates spatial and temporal statistics through
mean advection \citep{Taylor1938}, whereas random sweeping produces
Eulerian decorrelation even in the absence of a mean flow
\citep{Kraichnan1964,Tennekes1975,GotohRogalloHerringKraichnan1993,YeungSawford2002}.
Under statistical stationarity, Fourier transformation with respect
to time lag and spatial separations along homogeneous directions
yields the corresponding wavenumber--frequency spectra.
In this representation, mean convection produces a Doppler shift,
while random sweeping broadens the frequency distribution
\citep{WilczekNarita2012,WilczekStevensMeneveau2015,WuHe2021Spectra}.
These mechanisms are incorporated in the dynamic autoregressive
forcing model
\citep{WuHe2021Spectra,WuHe2021DAR}
and have also been examined in the fluctuation spectra of the
Reynolds normal stresses
\citep{ZhangNingWuHe2025}.

In physical space, the elliptic approximation (EA) maps two-time
correlations onto equal-time spatial correlations through
characteristic convection and sweeping velocities
\citep{HeZhang2006}.
For homogeneous shear flow, \citet{ZhaoHe2009} derived analytical
expressions for these velocities; the DNS assessments in that work
and in \citet{HeZhang2006} used turbulent channel flow.
Subsequent assessments and extensions have considered
Rayleigh--B\'enard convection
\citep{HeHeTong2010,ZhouLiLuLiu2011},
compressible channel flow \citep{YangYangChen2026}
and turbulent pipe flow \citep{LiXuHe2025}.
Although the mean velocity in HST is scale-independent, the
characteristic velocities describing turbulent space--time
correlations need not be.
The scale dependence of convection velocities reported in
sheared and wall-bounded flows
\citep{delAlamoJimenez2009,LiuChangGayme2020,CuiJacobi2024}
therefore motivates an assessment of whether the space--time
correlations in SS-HST can be described by scale-independent,
component-dependent effective decorrelation velocities.

Theoretical predictions for Eulerian temporal decorrelation provide
a further basis for examining the space--time similarity underlying
the EA.
For homogeneous isotropic turbulence, functional renormalisation
group analyses predict a Gaussian short-time decay of two-time
velocity correlations at high wavenumbers, followed by an exponential
decay at larger time lags
\citep{Canet2017,Canet2022};
the short-time behaviour has been corroborated by DNS
\citep{GorbunovaEtAl2021}.
For passive scalars, \citet{WangHe2025TK} combined mean convection,
random sweeping and white-noise advection in a solvable
Taylor--Kraichnan model.
The resulting correlations exhibit scale invariance and self-similar
iso-correlation contours in the inertial--convective subrange.
Analogous similarity properties have been established for passive
scalars advected by a coloured-noise velocity field
\citep{Wang_He2026}.
These results provide theoretical motivation for examining whether
similar space--time similarity holds in SS-HST, where mean shear
introduces statistical anisotropy and couples distinct velocity
components.

Two related questions therefore arise: whether velocity
autocorrelations exhibit approximate space--time similarity after
deterministic mean advection is accounted for, and whether
intercomponent temporal asymmetry persists in the same reference
frame.
For a linear mean velocity profile $U(y)=Sy$, shear--Galilean
symmetry relates correlations at a shear-normal position $y$ to
those at $y=0$ through the streamwise displacement $Sy\tau$, where
$S$ is the uniform mean shear rate and $\tau$ is the time lag
\citep{Zhou_Jingade_2024}.
This mapping removes the position-dependent displacement associated
with local mean advection while retaining the effects of shear on
the fluctuation dynamics.
Temporal asymmetry in the streamwise--shear-normal velocity
cross-correlation has been reported in turbulent shear flows
\citep{JachensEtAl2006}.
Examining this asymmetry in the local mean-flow frame allows us to
determine whether it can be explained by deterministic mean
advection alone.

In the present study, we derive the exact shear--Galilean mapping
for two-time velocity correlations and verify it using DNS of
SS-HST.
We further show that this mapping manifests as a Doppler shift in
wavenumber--frequency space.
In the local mean-flow frame, the streamwise velocity autocorrelation
exhibits approximate space--time similarity, with the time lag
mapping nearly linearly onto an equivalent equal-time streamwise
separation, consistent with random sweeping.
The EA reproduces the principal features of all three velocity
autocorrelations for streamwise separations when parameterised with
component-dependent effective decorrelation velocities.
We also demonstrate that the streamwise--shear-normal ($u$--$v$)
cross-correlation retains temporal asymmetry in this frame,
revealing statistical temporal ordering beyond deterministic
mean advection.
Together, these results provide quantitative constraints on the
representation of mean advection, component-dependent decorrelation
and intercomponent temporal asymmetry in models of turbulent
shear flows.

The remainder of the paper is organised as follows.
Section~\ref{sec:hst} describes the flow configuration, governing
equations and numerical methodology.
Section~\ref{sec:shear} derives and verifies the shear--Galilean
mapping.
Section~\ref{sec:elliptic} investigates approximate space--time
similarity and assesses the EA for the velocity autocorrelations.
Section~\ref{sec:uv} analyses the temporal asymmetry of the
streamwise--shear-normal cross-correlation and its implications
for intercomponent temporal ordering.
Conclusions are summarised in section~\ref{sec:conclusions}.

\section{Statistically stationary homogeneous shear turbulence}
\label{sec:hst}

\subsection{Flow configuration and governing equations}
\label{sec:configuration}

Consider incompressible HST with a constant imposed mean shear rate $S$.
We decompose the total velocity as $\boldsymbol V=Sy\boldsymbol e_x+\boldsymbol u$, where $\boldsymbol u=(u,v,w)$ denotes the velocity fluctuations and $\boldsymbol e_x$ is the streamwise unit vector. 
The coordinates $x$, $y$ and $z$ denote the streamwise, shear-normal and spanwise coordinates, respectively.
The velocity fluctuations are governed by
\begin{align}
    \frac{\partial\boldsymbol u}{\partial t}
    +Sy\frac{\partial\boldsymbol u}{\partial x}
    +Sv\boldsymbol e_x
    +(\boldsymbol u\boldsymbol\cdot\boldsymbol\nabla)
    \boldsymbol u
    &=-\boldsymbol\nabla p+\nu\nabla^2\boldsymbol u,
    \label{eq:flucteq}\\
    \boldsymbol\nabla\boldsymbol\cdot\boldsymbol u&=0,
    \label{eq:incomeq}
\end{align}
where $p$ is the kinematic pressure and $\nu$ is the kinematic viscosity.
The terms $Sy\partial_x\boldsymbol u$ and $Sv\boldsymbol e_x$ account for mean-flow advection and coupling to the mean shear, respectively.
The turbulent kinetic energy is supplied by the imposed mean shear, without any additional body force.

The simulations are conducted in a rectangular domain of size $L_x\times L_y\times L_z$, with periodic boundary conditions in the streamwise and spanwise directions and shear-periodic conditions in the shear-normal direction.
These boundary conditions yield
\begin{equation}
    g(x,y,z,t)
    =g(x+lL_x+mSL_yt,\,
       y+mL_y,\,
       z+nL_z,t)
    \label{eq:shear_periodic}
\end{equation}
for any fluctuating field $g$, with integers $l,m,n$.

The instantaneous volume-averaged turbulent kinetic energy, $K(t)=\avg{u_i u_i}_V/2$, obeys
\begin{equation}
    \frac{\dd K(t)}{\dd t}=P(t)-\varepsilon(t),
    \qquad
    P(t)=-S\avg{uv}_V,
    \qquad
    \varepsilon(t)
    =\nu\avg{\partial_j u_i\,\partial_j u_i}_V,
    \label{eq:energy_balance}
\end{equation}
where $P$ and $\varepsilon$ are the turbulent kinetic energy production and dissipation rates, respectively,
$\avg{\cdot}_V$ denotes an instantaneous volume average, and repeated indices imply summation.
To quantify the statistical stationarity of $f(t)$ and the convergence of its time average, we define the running time average $\overline f(t)=\frac{1}{t-t_0} \int_{t_0}^{t}f(t')\,\dd t'$, where $t_0$ denotes the beginning of the averaging interval.

\subsection{Numerical procedure}
\label{sec:numerics}

We perform the DNS using a hybrid solver based on the pressure-eliminated velocity--vorticity formulation~\citep{SekimotoDongJimenez2016}.
Fourier spectral discretisation is used in the streamwise and spanwise directions, whereas derivatives in the shear-normal direction are approximated using a seven-point, sixth-order compact finite-difference scheme.
The primary evolution variables are the shear-normal vorticity, $\omega_y=\partial_z u-\partial_x w$, and the Laplacian of the shear-normal velocity, $\phi=\nabla^2v$.
The horizontally averaged streamwise and spanwise velocities are evolved separately.
For non-zero horizontal wavenumbers $(k_x,k_z)$, the shear-normal velocity is recovered from
\begin{equation}
    \left(
    \frac{\partial^2}{\partial y^2}
    -k_x^2-k_z^2
    \right)\hat v=\hat\phi,
    \label{eq:helmholtz}
\end{equation}
while the remaining velocity components are reconstructed from incompressibility and $\hat\omega_y$.
The Helmholtz equation is inverted using the modified wavenumbers of the compact scheme, with shear-periodic boundary conditions enforced through time-dependent phase factors.
Time integration employs a three-stage, third-order explicit Runge--Kutta scheme, with the mean-advection term $Sy\partial_x$ treated analytically using an integrating factor.
The nonlinear terms are evaluated pseudospectrally, with four horizontal phase shifts used to remove aliasing errors from quadratic nonlinearities in the periodic directions.

In unbounded HST, the turbulent kinetic energy and characteristic length scales generally grow with time. 
Confining the largest turbulent motions within a finite computational domain, however, may sustain a statistically stationary state~\citep{Pumir1996,SekimotoDongJimenez2016,DongLozanoDuranSekimotoJimenez2017}. 
The choice of domain aspect ratios is therefore crucial, as inappropriate ratios may introduce spurious bursts associated with the box-passing period. 
To mitigate these finite-domain effects, we follow the geometric criteria $2<L_x/L_z\lesssim 5$ and $L_y/L_x>1/2$, according to \citet{SekimotoDongJimenez2016} and \citet{DongLozanoDuranSekimotoJimenez2017}.

We consider two cases, denoted by R2000 and R12500, with shear Reynolds numbers $Re_z=SL_z^2/\nu=2000$ and $12500$, respectively. The computational units are chosen such that $S=1$
and $L_z=2\pi$. 
For R2000, we set $L_x/L_z=5$, at the upper limit of the recommended range, to accommodate the larger streamwise separations required for the space--time correlation analysis. 
For R12500, we choose $L_x/L_z=3$. The corresponding shear-normal-to-streamwise aspect ratios $L_y/L_x$ are $0.6$ and $2/3$, respectively, both satisfying the criterion $L_y/L_x>1/2$. 
The computational parameters for the two cases are summarised in table~\ref{tab:present-hst-parameters}.

\begin{table}
    \centering
    \small
    \setlength{\tabcolsep}{8pt}
    \renewcommand{\arraystretch}{1.25}
    \begin{tabular}{@{}ccccccc@{}}
    Case
    & $Re_z$
    & $N_x\times N_y\times N_z$
    & $(L_x,L_y,L_z)$
    & $\Delta x/\eta$
    & $\Delta y/\eta$
    & $\Delta z/\eta$ \\
    R2000
    & $2000$
    & $320\times288\times96$
    & $(10\pi,6\pi,2\pi)$
    & $1.60\pm0.06$
    & $1.06\pm0.04$
    & $1.06\pm0.04$ \\
    R12500
    & $12500$
    & $768\times512\times256$
    & $(6\pi,4\pi,2\pi)$
    & $1.42\pm0.10$
    & $1.42\pm0.10$
    & $1.42\pm0.10$ \\
    \end{tabular}
    \caption{
   DNS parameters for SS-HST. The grid-spacing ratios \(\Delta x/\eta\), \(\Delta y/\eta\) and \(\Delta z/\eta\) are reported as time means ± standard deviations. Here, \(\Delta x=L_x/N_x\), \(\Delta y=L_y/N_y\) and \(\Delta z=L_z/N_z\), and \(\eta(t)=[\nu^3/\varepsilon(t)]^{1/4}\) is the instantaneous Kolmogorov length scale.
    }
    \label{tab:present-hst-parameters}
\end{table}

\begin{figure}
    \centering
    \paperfig[\linewidth]{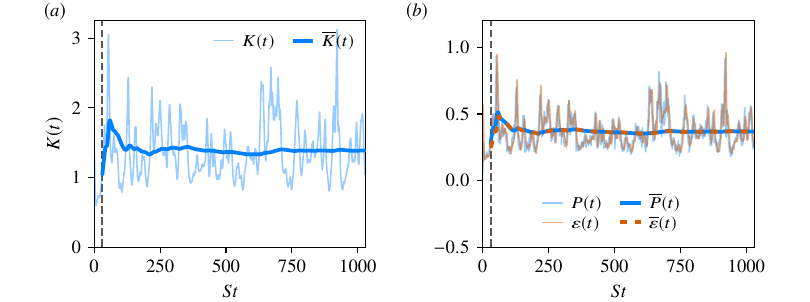}
    \caption{
Temporal evolution of volume-averaged turbulence
statistics in SS-HST (R12500).
(a) Turbulent kinetic energy $K(t)$ and its
running average $\overline{K}(t)$.
(b) Turbulence production $P(t)$ and dissipation
$\varepsilon(t)$, together with their
respective running averages.
The vertical dashed line marks the beginning of the time-averaging interval, $St_0=30$.
}
    \label{fig:bulk_statistics}
\end{figure}

The statistical stationarity of the two cases is assessed
using the turbulent kinetic-energy balance
\eqref{eq:energy_balance}.
Figure~\ref{fig:bulk_statistics} shows the temporal evolution
of the turbulent kinetic energy and the corresponding
production and dissipation rates for R12500.
Although the instantaneous quantities exhibit substantial
fluctuations, their running averages remain nearly constant
after the initial transient, which ends at $St_0=30$.
Over the sampling interval $30\leq St\leq1030$, the
time-averaged production and dissipation rates are
$\overline{P}=0.36864$ and
$\overline{\varepsilon}=0.36857$, respectively,
with a relative imbalance of approximately $0.019\,\%$.
The R2000 case exhibits similarly good agreement between
production and dissipation, with
$\overline{P}=0.54184$ and
$\overline{\varepsilon}=0.54159$ over the same sampling
interval, corresponding to a relative imbalance of
approximately $0.05\,\%$.
Together with the nearly constant running averages of
the turbulent kinetic energy, these results confirm
the statistical stationarity of both cases over the
sampling interval.

The time-averaged flow statistics are summarised in table~\ref{tab:present-hst-statistics}.
The instantaneous fluctuation intensity is defined as $q^2=\avg{u_i u_i}_V=2K$, where $\avg{\cdot}_V$ denotes a volume average and $K$ is the turbulent kinetic energy.
The component root-mean-square (r.m.s.) velocities are $u_{\mathrm{rms}}=\avg{u^2}_V^{1/2}$, $v_{\mathrm{rms}}=\avg{v^2}_V^{1/2}$ and $w_{\mathrm{rms}}=\avg{w^2}_V^{1/2}$.
We estimate the Taylor-microscale Reynolds number using the isotropic relation $Re_\lambda=q^2[5/(3\nu\varepsilon)]^{1/2}$, with the dissipation length scale $L_\varepsilon=(q^2/3)^{3/2}/\varepsilon$ and dimensionless shear parameter $S^*=Sq^2/\varepsilon$.
The tabulated quantities are obtained by averaging their instantaneous values over the sampling interval $t_0\leq t\leq t_{\mathrm{end}}$.

\begin{table}
    \centering
    \small
    \setlength{\tabcolsep}{10pt}
    \renewcommand{\arraystretch}{1.2}
    \begin{tabular}{@{}cccccccc@{}}
    Case
    & $ST$
    & $Re_\lambda$
    & $u_{\mathrm{rms}}/(SL_z)$
    & $v_{\mathrm{rms}}/(SL_z)$
    & $w_{\mathrm{rms}}/(SL_z)$
    & $L_\varepsilon/L_z$
    & $S^*$ \\
    R2000
    & $1000$
    & $49$
    & $0.212$
    & $0.167$
    & $0.163$
    & $0.443$
    & $7.28$ \\
    R12500
    & $1000$
    & $105$
    & $0.183$
    & $0.131$
    & $0.136$
    & $0.388$
    & $7.67$ \\
    \end{tabular}
    \caption{
    Time-averaged flow statistics of the SS-HST simulations,
    where $ST=S(t_{\mathrm{end}}-t_0)$ is the
    nondimensional averaging duration.
    }
    \label{tab:present-hst-statistics}
\end{table}

\begin{figure}
    \centering
    \paperfig[\linewidth]{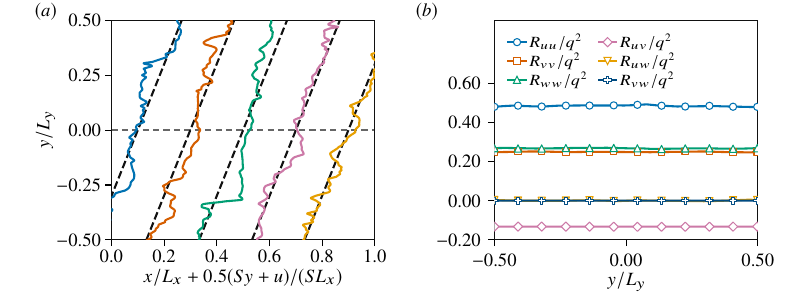}
    \caption{
    Shear-normal profiles of the streamwise velocity and
    Reynolds stresses in SS-HST (R12500).
    (a) Instantaneous total streamwise velocity $Sy+u$
    at $z=0$ and
    $x/L_x=0.1,\,0.3,\,0.5,\,0.7$ and $0.9$,
    plotted as $x/L_x+(Sy+u)/(2SL_x)$.
    Dashed lines indicate the imposed linear mean-shear profile.
    (b) Normalised Reynolds stresses
    $\langle u_i u_j\rangle_{x,z,t}/q^2(y)$.
    }
    \label{fig:profiles}
\end{figure}

The streamwise velocity follows the imposed linear mean-shear
profile, whereas the Reynolds stresses exhibit pronounced
componentwise anisotropy and weak variation in the
shear-normal direction.
As shown in figure~\ref{fig:profiles}(a), the instantaneous
total streamwise velocity $Sy+u$ fluctuates about the
imposed linear mean profile.
Figure~\ref{fig:profiles}(b) shows the normalised Reynolds
stresses $\avg{u_i u_j}_{x,z,t}/q^2(y)$, where
$q^2(y)=\avg{u_i u_i}_{x,z,t}$.
The streamwise normal stress is the largest of the three
normal stresses, whereas the shear stress
$\avg{uv}_{x,z,t}$ is negative and the remaining
off-diagonal stresses are negligible.
Despite this pronounced anisotropy, the normalised
Reynolds stresses exhibit only weak dependence on $y$,
consistent with the statistical homogeneity of HST.

\begin{figure}
    \centering
    \paperfig[\linewidth]{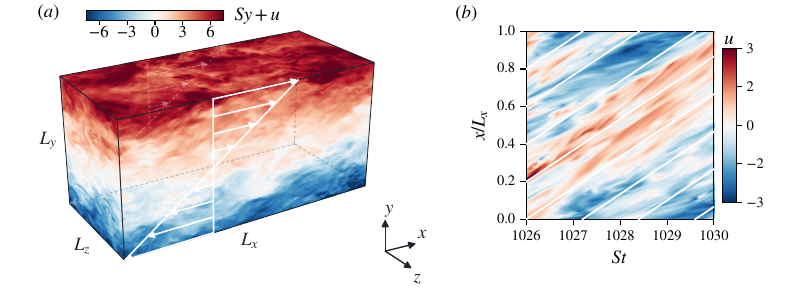}
\caption{
Instantaneous velocity field and space--time evolution
in SS-HST (R12500).
(a) Three-dimensional distribution of the total
streamwise velocity $Sy+u$ at $St=1030$.
(b) Space--time diagram of the streamwise velocity
fluctuation $u$ at $y/L_y=1/4$ in the
$(St,x/L_x)$ plane.
White lines indicate the mean-flow trajectories
$x-Syt=\mathrm{const.}$
}
    \label{fig:shear_domain}
\end{figure}

The imposed mean shear shapes the instantaneous streamwise
velocity field and imprints a characteristic
mean-advection pattern on the space--time evolution
of its fluctuations.
The snapshot of the total streamwise velocity $Sy+u$
in figure~\ref{fig:shear_domain}(a) reveals turbulent
fluctuations superposed on the imposed linear mean profile.
Figure~\ref{fig:shear_domain}(b) presents the space--time
distribution of $u$ at $y/L_y=1/4$, where the turbulent
structures are preferentially aligned with the
mean-advection trajectories
$x=Syt+\mathrm{const.}$
Departures from these trajectories indicate turbulent
evolution beyond deterministic mean-flow advection,
motivating the subsequent investigation of mean-shear
advection and remaining temporal decorrelation through
space--time velocity correlations.

\section{Shear--Galilean symmetry of space--time correlations}
\label{sec:shear}

\subsection{Laboratory-frame space--time correlations}
\label{sec:space_time_correlations}
The laboratory-frame space--time correlations characterise
the spatiotemporal organisation of velocity fluctuations
at a fixed shear-normal position $y$.
We consider the two-point, two-time correlations
\begin{equation}
    C_{ij}(r_x,r_z,\tau;y)
    \equiv
    \frac{
    \avg{
    u_i(x,y,z,t)
    u_j(x+r_x,y,z+r_z,t+\tau)
    }_{x,z,t}
    }{R_{ij}},
    \label{eq:defcorr}
\end{equation}
where $(u_1,u_2,u_3)=(u,v,w)$ and
$R_{ij}=\avg{u_i u_j}$ denotes the Reynolds stress.
For $R_{ij}\ne0$, this normalisation gives
$C_{ij}(0,0,0;y)=1$.
The streamwise and spanwise sections correspond to
$r_z=0$ and $r_x=0$, respectively.
The statistical symmetries of HST imply
$R_{13}=R_{23}=0$.
We therefore focus on $C_{uu}$, $C_{vv}$, $C_{ww}$
and $C_{uv}$.

From \eqref{eq:flucteq}, we derive the exact evolution equations 
\begin{subequations}
\label{eq:correlation_evolution}
\begin{align}
    \left(\partial_\tau+Sy\partial_{r_x}\right)C_{uu}
    +S\frac{R_{uv}}{R_{uu}}C_{uv}
    &=
    \mathcal T_{uu}+\mathcal P_{uu}+\mathcal D_{uu},
    \label{eq:correlation_evolution_uu}
    \\
    \left(\partial_\tau+Sy\partial_{r_x}\right)C_{vv}
    &=
    \mathcal T_{vv}+\mathcal P_{vv}+\mathcal D_{vv},
    \label{eq:correlation_evolution_vv}
    \\
    \left(\partial_\tau+Sy\partial_{r_x}\right)C_{ww}
    &=
    \mathcal T_{ww}+\mathcal P_{ww}+\mathcal D_{ww},
    \label{eq:correlation_evolution_ww}
    \\
    \left(\partial_\tau+Sy\partial_{r_x}\right)C_{uv}
    &=
    \mathcal T_{uv}+\mathcal P_{uv}+\mathcal D_{uv},
    \label{eq:correlation_evolution_uv}
\end{align}
\end{subequations}
for these correlations in SS-HST (detailed in Appendix~\ref{app:evolution}), with the dependence on $(r_x,r_z,\tau;y)$ suppressed for brevity.
The terms $\mathcal T_{ij}$, $\mathcal P_{ij}$ and
$\mathcal D_{ij}$ denote the nonlinear, pressure and
viscous contributions, respectively, each normalised
by $R_{ij}$.
The operator $Sy\partial_{r_x}$ represents mean-flow
advection, whereas the term
$S(R_{uv}/R_{uu})C_{uv}$ describes explicit mean-shear
coupling in the equation for $C_{uu}$.
This coupling term appears only when the velocity
component at the later point is streamwise.
Its absence from the other three equations does not
imply that these correlations are unaffected by shear.
Although equal-time spatial statistics are homogeneous,
laboratory-frame two-time correlations at fixed
separation can depend on $y$ through the local mean
velocity $U(y)=Sy$.

\begin{figure}
\centering
\paperfig[\linewidth]{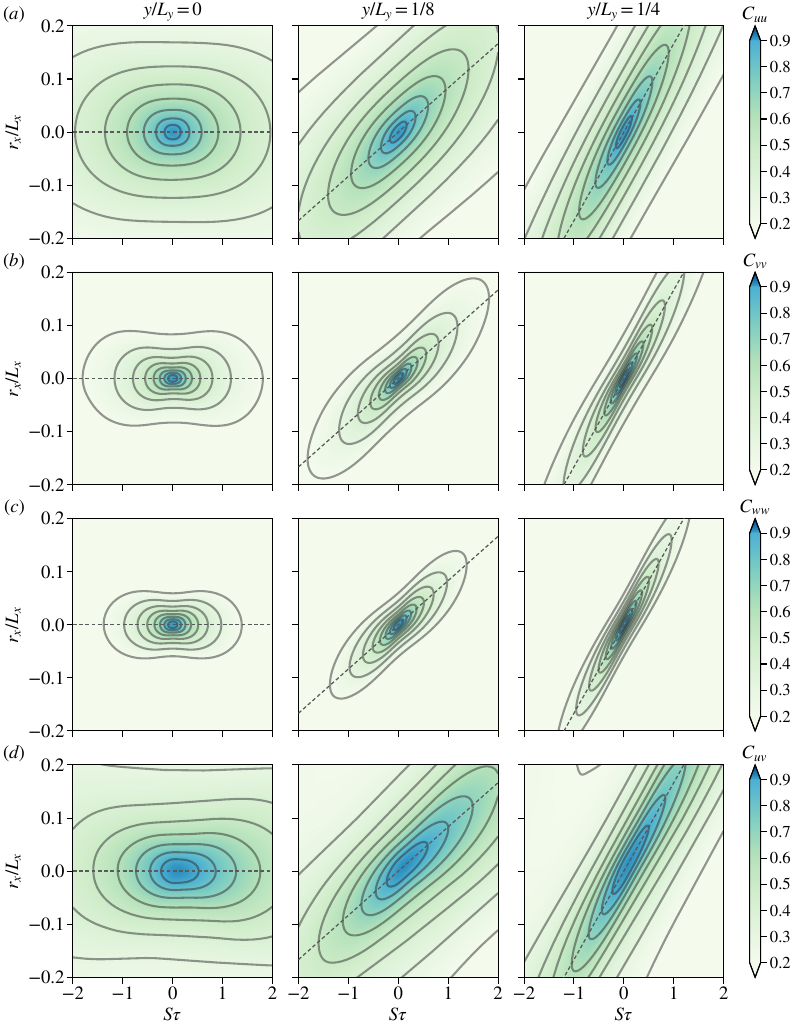}
\caption{
Space--time velocity correlation contours for SS-HST (R12500).
The correlations are shown in the $(\tau,r_x)$ plane at $r_z=0$:
(a) $C_{uu}$, (b) $C_{vv}$, (c) $C_{ww}$ and
(d) $C_{uv}$. Columns correspond to
$y/L_y=0$, $1/8$ and $1/4$, from left to right.
Solid black contours indicate correlation levels
from $0.2$ to $0.9$ in increments of $0.1$,
and dashed lines indicate the mean-shear advection
trajectories $r_x=Sy\tau$.
}
\label{fig:lab_correlation_rx}
\end{figure}

The streamwise correlations exhibit spatial anisotropy and
reveal the effects of mean-shear advection and remaining
temporal decorrelation.
Figure~\ref{fig:lab_correlation_rx} presents the streamwise
sections of $C_{uu}$, $C_{vv}$, $C_{ww}$ and $C_{uv}$
at $y/L_y=0$, $1/8$ and $1/4$.
At zero time lag, the broad streamwise extents of $C_{uu}$
and $C_{uv}$ indicate that streamwise velocity fluctuations
remain spatially coherent and correlated with shear-normal
fluctuations over relatively large separations.
These features are consistent with the streamwise elongation
of turbulent structures by mean shear
\citep{Pumir1996,SekimotoDongJimenez2016}.
At finite time lags, the correlation contours exhibit
a position-dependent inclination that approximately
follows the mean-shear advection trajectories
$r_x=Sy\tau$, as indicated by the dashed lines, in
agreement with \eqref{eq:correlation_evolution}.
The closed contours further indicate temporal decorrelation
beyond deterministic mean-flow advection, which is not
captured by Taylor's frozen-turbulence hypothesis \citep{Taylor1938}.
The correlation evolution equation further identifies
contributions from direct mean-shear coupling, nonlinear
interactions, pressure and viscous effects.

Statistical stationarity and spatial homogeneity imply the exchange symmetry 
\begin{equation}\label{eq:exchange_symm}
    C_{ij}(r_x,r_z,\tau;y)
    =
    C_{ji}(-r_x,-r_z,-\tau;y)
\end{equation}
of the two-point correlations.
For the autocorrelations, \eqref{eq:exchange_symm} reduces to
point symmetry about the origin in the $(\tau,r_x)$
plane at $r_z=0$, as observed in
figures~\ref{fig:lab_correlation_rx}(a--c).
For the cross-correlation, however, the exchange symmetry
relates $C_{uv}$ to $C_{vu}$ rather than to itself,
and therefore does not generally require point symmetry
of $C_{uv}$, as illustrated in
figure~\ref{fig:lab_correlation_rx}(d).

\begin{figure}
\centering
\paperfig[\linewidth]{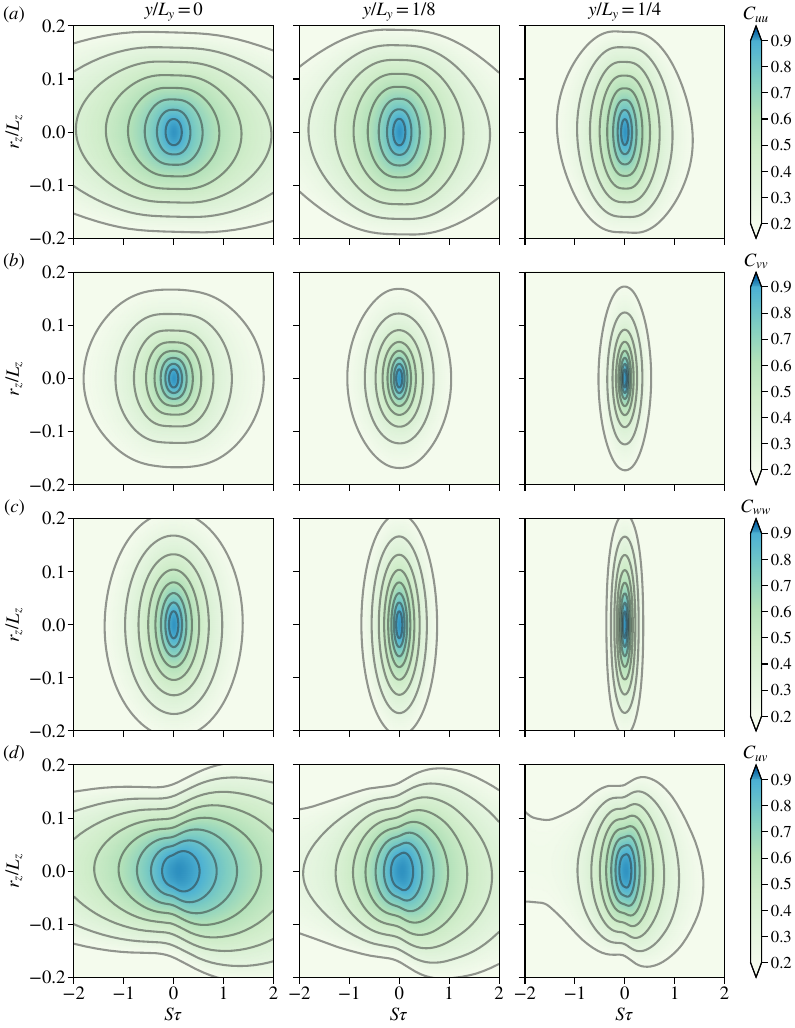}
\caption{
Space--time velocity correlation contours for SS-HST (R12500).
The correlations are shown in the $(\tau,r_z)$ plane at $r_x=0$:
(a) $C_{uu}$, (b) $C_{vv}$, (c) $C_{ww}$ and
(d) $C_{uv}$. Columns correspond to
$y/L_y=0$, $1/8$ and $1/4$, from left to right.
Solid black contours indicate correlation levels
from $0.2$ to $0.9$ in increments of $0.1$.
}
\label{fig:lab_correlation_rz}
\end{figure}

The spanwise sections show the position dependence of apparent temporal decorrelation and the distinct temporal symmetries of the auto- and cross-correlations. Figure~\ref{fig:lab_correlation_rz} presents $C_{uu}$, $C_{vv}$, $C_{ww}$ and $C_{uv}$ in the $(\tau,r_z)$ plane at $r_x=0$ for the same shear-normal positions. As $y$ increases, the contours become narrower in the temporal direction, consistent with faster apparent decorrelation associated with local mean-flow advection. For the autocorrelations, exchange symmetry and spanwise reflection symmetry imply $C_{ii}(0,r_z,\tau;y)=C_{ii}(0,r_z,-\tau;y)$, as observed in figures~\ref{fig:lab_correlation_rz}(a--c). The cross-correlation $C_{uv}$ is not constrained to be even in $\tau$ and exhibits temporal asymmetry in figure~\ref{fig:lab_correlation_rz}(d).

\subsection{Shear--Galilean symmetry and DNS validation}
\label{sec:shear_galilean}

Shear--Galilean symmetry relates space--time correlations
at different shear-normal positions through a combined
translation and change of reference frame.
Shifting the shear-normal origin by $a$ and moving
with the corresponding mean velocity $Sa$ gives
\begin{equation}
    x'=x-Sat,\qquad y'=y-a,\qquad z'=z,\qquad t'=t.
\end{equation}
The fluctuation equations retain their form under this
transformation, while the separations become
$r_x'=r_x-Sa\tau$ and $r_z'=r_z$.
For a fluctuation ensemble invariant under this
transformation~\citep{Zhou_Jingade_2024}, choosing
$a=y$ maps the reference position to $y'=0$ and yields
\begin{equation}
    C_{ij}(r_x,r_z,\tau;y)
    =
    C_{ij}(r_x-Sy\tau,r_z,\tau;0).
    \label{eq:shear_reference}
\end{equation}
Thus, the position dependence of the laboratory-frame
correlations is accounted for by the deterministic
streamwise displacement $Sy\tau$.
Introducing $\xi=r_x-Sy\tau$ removes this displacement
and reduces the operator
$\partial_\tau+Sy\partial_{r_x}$
in~\eqref{eq:correlation_evolution} to a time-lag
derivative at fixed $\xi$, while retaining the
remaining temporal decorrelation.

\begin{figure}
\centering
\paperfig{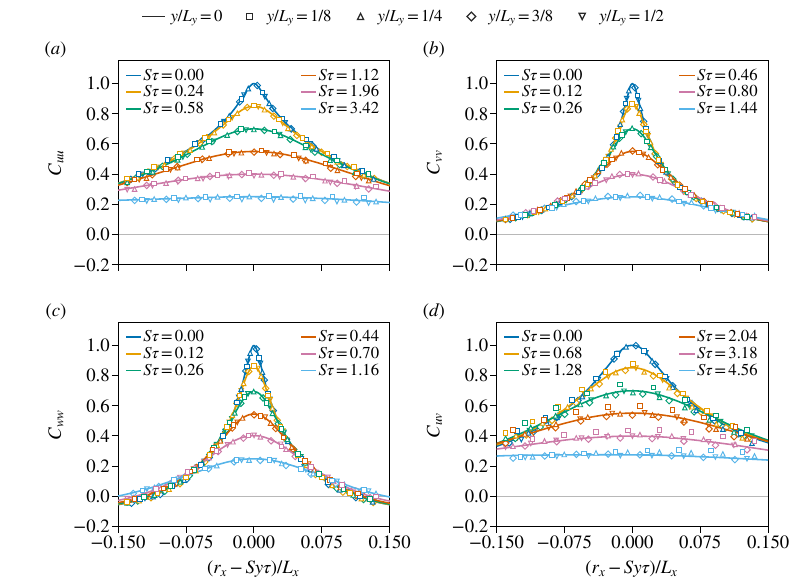}
\caption{
Space--time velocity correlations in SS-HST (R12500)
at $r_z=0$, plotted against the shear-corrected
streamwise separation $(r_x-Sy\tau)/L_x$
for different time lags.
Panels (a)--(d) show $C_{uu}$, $C_{vv}$,
$C_{ww}$ and $C_{uv}$, respectively.
Correlations at different shear-normal positions
collapse onto the corresponding curves at $y=0$.
}
\label{fig:shear_shift_test}
\end{figure}

The DNS results support this exact shear--Galilean
mapping through the collapse of correlations at
different shear-normal positions.
Figure~\ref{fig:shear_shift_test} shows the streamwise
sections of $C_{uu}$, $C_{vv}$, $C_{ww}$ and $C_{uv}$
plotted against the shear-corrected separation
$\xi=r_x-Sy\tau$ at different time lags.
The correlations at different shear-normal positions
collapse onto the corresponding reference-plane
curves at $y=0$, confirming the translation predicted
by \eqref{eq:shear_reference}. In wavenumber--frequency space, the same
shear--Galilean symmetry manifests itself as a
shear-induced Doppler shift.
The wavenumber--frequency spectrum is defined as
$\Phi_{ij}(k_x,k_z,\omega;y)
=\int C_{ij}(r_x,r_z,\tau;y)
e^{-\mathrm{i}(k_xr_x+k_zr_z-\omega\tau)}
\,\dd r_x\,\dd r_z\,\dd\tau.$ Substitution of \eqref{eq:shear_reference} into this
definition gives
\begin{equation}
    \Phi_{ij}(k_x,k_z,\omega;y)
    =
    \Phi_{ij}(k_x,k_z,\omega-k_xSy;0),
    \label{eq:shear_doppler}
\end{equation}
corresponding to a frequency shift
$\Delta\omega=k_xSy$.
The derivation is given in Appendix~\ref{app:spectrum}.
Thus, mean-shear advection produces a deterministic
frequency shift while leaving the remaining spectral
broadening unchanged.

\begin{figure}
\centering
\paperfig{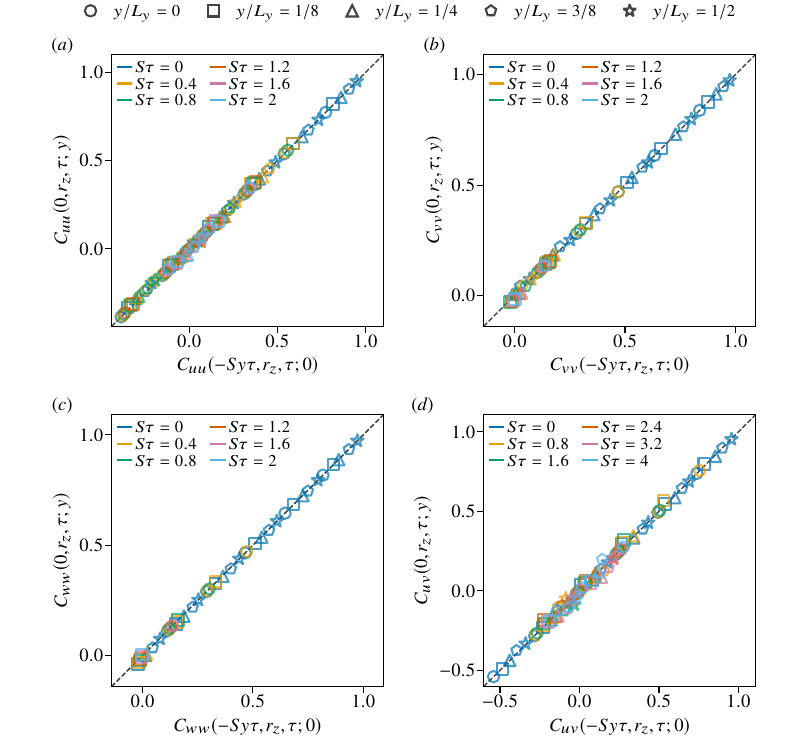}
\caption{
Comparison of the space--time correlations
$C_{ij}(0,r_z,\tau;y)$ and
$C_{ij}(-Sy\tau,r_z,\tau;0)$ for SS-HST (R12500):
(a) $C_{uu}$, (b) $C_{vv}$,
(c) $C_{ww}$ and (d) $C_{uv}$.
}
\label{fig:shear_spanwise_test}
\end{figure}

The shear--Galilean symmetry also explains the faster apparent temporal decorrelation at larger $|y|$ observed in the spanwise sections of figure~\ref{fig:lab_correlation_rz}. Setting $r_x=0$ in \eqref{eq:shear_reference} gives
\[
C_{ij}(0,r_z,\tau;y)=C_{ij}(-Sy\tau,r_z,\tau;0),
\]
showing that increasing $|y|$ corresponds to sampling larger streamwise separations in the reference plane. Figure~\ref{fig:shear_spanwise_test} verifies this relation by comparing the correlations at different shear-normal positions and time lags. The close agreement of the data points with the equality lines confirms the shear--Galilean symmetry.

\section{Space--time similarity and elliptic approximation of velocity autocorrelations}
\label{sec:elliptic}

\subsection{Space--time similarity of velocity fluctuations}
\label{sec:space_time_similarity}

The second-order space--time structure function provides
a measure of the decorrelation of velocity fluctuations
across spatial and temporal separations.
For the streamwise velocity component, it is defined as
\begin{equation}
  S_2(r_x,\tau;y)
  =
  \avg{[u(x+r_x,y,z,t+\tau)-u(x,y,z,t)]^2}_{x,z,t},
  \label{eq:S2def}
\end{equation}
where statistical stationarity and homogeneity give
the relation to the normalised space--time correlation
\begin{equation}
  S_2(r_x,\tau;y)
  =
  2\avg{u^2}
  [1-C_{uu}(r_x,0,\tau;y)].
  \label{eq:S2_Cuu}
\end{equation}

The shear--Galilean symmetry enables an exact separation of remaining temporal decorrelation from deterministic mean-shear advection.
Specifically, \eqref{eq:shear_reference} yields
\begin{equation}
  S_2(r_x,\tau;y)
  =
  S_2(r_x-Sy\tau,\tau;0).
  \label{eq:S2_shear_symmetry}
\end{equation}
Thus, the deterministic displacement due to mean-shear
advection can be removed by introducing the
shear-corrected separation
$\xi=r_x-Sy\tau$.
The resulting structure function describes the temporal
evolution relative to the reference plane $y=0$,
without the apparent position dependence induced
by mean-shear advection.

Dynamic scaling provides a framework for relating
the spatial and temporal scaling of velocity
fluctuations through a dynamic exponent
\citep{Lvov1997,RayMitraPandit2008,Pandit2008,Canet2022}.
In homogeneous isotropic turbulence, statistical
homogeneity eliminates the dependence on the reference
position, and the structure function is written as
$S_2(r_x,\tau)$.
Although turbulent fluctuations may exhibit dynamic
multiscaling, a single-exponent scaling form can be
considered over a suitable range of scales:
\begin{equation}
  S_2(r_x,\tau)
  \sim |r_x|^{\xi_2}
  F_2\!\left(\frac{\tau}{|r_x|^{z_2}}\right)
  \sim |\tau|^{\zeta_2}
  G_2\!\left(\frac{r_x}{|\tau|^{1/z_2}}\right),
  \label{eq:dynamic_scaling}
\end{equation}
where $\xi_2$ and $\zeta_2$ are the spatial and temporal
scaling exponents, respectively, and
$z_2=\xi_2/\zeta_2$ is the dynamic exponent.
The corresponding equal-time spatial and single-point
temporal scaling laws are
\begin{equation}
  S_2(r_x,0)\sim |r_x|^{\xi_2},
  \qquad
  S_2(0,\tau)\sim |\tau|^{\zeta_2}.
  \label{eq:spatial_temporal_scaling}
\end{equation}

The dynamic exponent depends on the dominant
temporal decorrelation mechanism and the reference
frame in which the velocity fluctuations are observed.
Under Kolmogorov phenomenology, the characteristic
eddy-turnover time scales as
$\tau_r\sim\varepsilon^{-1/3}r^{2/3}$
\citep{Kolmogorov1941,Kraichnan1965}.
When large-scale sweeping effects are removed,
as in a quasi-Lagrangian description, this remaining
turnover time corresponds to the Kolmogorov dynamic
exponent $z_2=2/3$
\citep{BelinicherLvov1987,Lvov1997,
MitraPandit2004,Pandit2008}.
In the Eulerian frame, however, the temporal
decorrelation of small-scale fluctuations is strongly
influenced by random sweeping by energy-containing
eddies
\citep{Kraichnan1964,Tennekes1975,Chen1989,Nelkin1990}.
When random sweeping dominates, the characteristic
decorrelation time scales as
$\tau_{\mathrm{sw}}\sim r/V$, where $V$ is a
characteristic sweeping velocity.
This leads to $z_2=1$ and hence
$\zeta_2=\xi_2$ within the single-exponent scaling
description, consistent with numerical and theoretical
studies of isotropic turbulence
\citep{Sanada1992,Kaneda1993}.
More recently, functional renormalisation group (FRG)
analyses have predicted sweeping-dominated Gaussian
decay of Eulerian two-time velocity correlations
in Fourier space at short time lags, followed by
exponential decay at longer time lags in the
large-wavenumber regime
\citep{Canet2017,TarpinCanet2018,Canet2022}.

In turbulent shear flows, space--time velocity statistics
reflect the combined effects of mean-flow advection,
random sweeping, shear-induced distortion and nonlinear
eddy deformation
\citep{ZhaoHe2009,deMareMann2016,HeJinYang2017}.
Motivated by the Eulerian random-sweeping picture~\citep{Kraichnan1964,Tennekes1975,Canet2022}, we propose the dynamic-scaling form 
\begin{equation}
  S_2(r_x,\tau;y)
  \sim |\tau|^{\zeta_2}
  G_2\!\left(
    \frac{r_x-Sy\tau}{|\tau|^{1/z_2}}
  \right)
  \label{eq:dynamic_scaling_shear}
\end{equation}
for the second-order structure function in SS-HST.
The advective shift $Sy\tau$ explicitly accounts for mean-shear advection and follows exactly from shear--Galilean symmetry. In contrast, the dynamic exponent $z_2$ remains to be determined from DNS.

A parametric mapping between temporal and spatial
separations provides a means of characterising the
dynamic scaling of velocity fluctuations.
To this end, we compare the structure function along
the mean-advection ridge $r_x=Sy\tau$ with its
equal-time spatial counterpart, following the spirit
of extended self-similarity
\citep{Benzi1993,YangYangChen2026}.
The shear--Galilean symmetry gives
$S_2(Sy\tau,\tau;y)=S_2(0,\tau;0)$.
We introduce an equivalent equal-time streamwise
separation $r_x^*$ through the implicit relation
\begin{equation}
  S_2(Sy\tau^*,\tau^*;y)
  =
  S_2(r_x^*,0;y).
  \label{eq:S2mapping}
\end{equation}
If the spatial and temporal structure functions
exhibit power-law scaling over the corresponding
ranges, the dynamic scaling relation implies
\begin{equation}
  r_x^*\sim(\tau^*)^{\zeta_2/\xi_2}
  =(\tau^*)^{1/z_2}.
  \label{eq:dynamic_exponent_mapping}
\end{equation}

\begin{figure}
\centering
\paperfig[\linewidth]{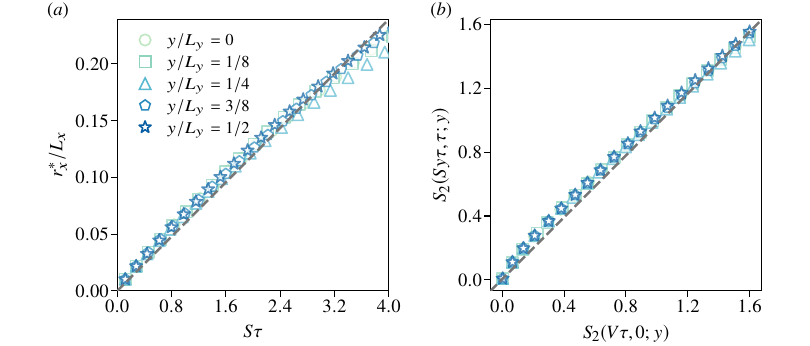}
\caption{
Space--time similarity of the second-order
streamwise velocity structure function in SS-HST (R12500).
(a) Equivalent equal-time streamwise separation \(r_x^\ast\) as a function of time lag \(\tau^\ast\), determined from \(S_2(Sy\tau^\ast,\tau^\ast;y)=S_2(r_x^\ast,0;y)\). The dashed line denotes a linear fit through the origin, \(r_x^\ast=V\tau^\ast\), yielding an effective decorrelation velocity of \(V/(SL_z)=0.1795\).
(b) Comparison of the structure function
$S_2(Sy\tau,\tau;y)$ along the mean-advection
trajectory with its equal-time spatial counterpart
$S_2(V\tau,0;y)$. The dashed line indicates equality.
}
\label{fig:S2}
\end{figure}

The DNS results show that the equivalent equal-time streamwise separation $r_x^*$ increases approximately linearly with the time lag $\tau^*$ in figure~\ref{fig:S2}a. A linear fit through the origin, $r_x^*=V\tau^*$, yields an effective decorrelation velocity of $V/(SL_z)=0.1795$. The fitted slope $V$ maps a time lag along the mean-advection trajectory to an equal-time streamwise separation at the same value of $S_2$. Over the range examined, this near-linear mapping is consistent with sweeping-like space--time scaling with $z_2\simeq1$ and gives
\begin{equation}
  S_2(Sy\tau,\tau;y)
  =
  S_2(0,\tau;0)
  \simeq S_2(V\tau,0;y).
  \label{eq:S2collapse}
\end{equation}
The first equality follows exactly from
shear--Galilean symmetry, whereas the second expresses
an approximate space--time similarity, as supported
by the DNS results in figure~\ref{fig:S2}(b). The residual decorrelation in SS-HST
therefore exhibits space--time similarity consistent
with random-sweeping scaling.
The effective decorrelation velocity $V$ characterises
the combined influence of different decorrelation
mechanisms, including residual shear-induced distortion,
nonlinear interactions and viscous diffusion.

\subsection{Elliptic approximation to streamwise space--time correlations}
\label{sec:EA_theory}

The space--time similarity motivates an EA that
incorporates both mean-shear advection and remaining
temporal decorrelation.
For $z_2=1$, the spatial and temporal scaling
exponents satisfy $\xi_2=\zeta_2$.
The scaling function $G_2(\chi)$ in \eqref{eq:dynamic_scaling_shear} approaches a
finite, non-zero constant as $|\chi|\to0$ and
scales as $|\chi|^{\zeta_2}$ as $|\chi|\to\infty$,
corresponding to the temporal and spatial scaling
limits, respectively.
A simple interpolation ansatz consistent with these asymptotic limits is
\begin{equation}
 G_2(\chi)\sim(\chi^2+V^2)^{\zeta_2/2},
 \qquad
 \chi=\frac{r_x-Sy\tau}{\tau},
 \label{eq:G_interp}
\end{equation}
where $V$ is an effective decorrelation velocity.
Substitution into the dynamic-scaling form yields
$S_2(r_x,\tau;y)\sim r_{\mathrm{EA}}^{\zeta_2}$, with
\begin{equation}
 r_{\mathrm{EA}}
 =\sqrt{(r_x-Sy\tau)^2+(V\tau)^2}.
 \label{eq:rEA}
\end{equation}
This effective separation underlies the EA model
\begin{equation}
 C_{uu}(r_x,0,\tau;y)
 \simeq C_{uu}(r_{\mathrm{EA}},0,0;y),
 \label{eq:EA_HST}
\end{equation}
which relates the space--time correlation to its
equal-time spatial counterpart.

\begin{figure}
\centering
\paperfig[\linewidth]{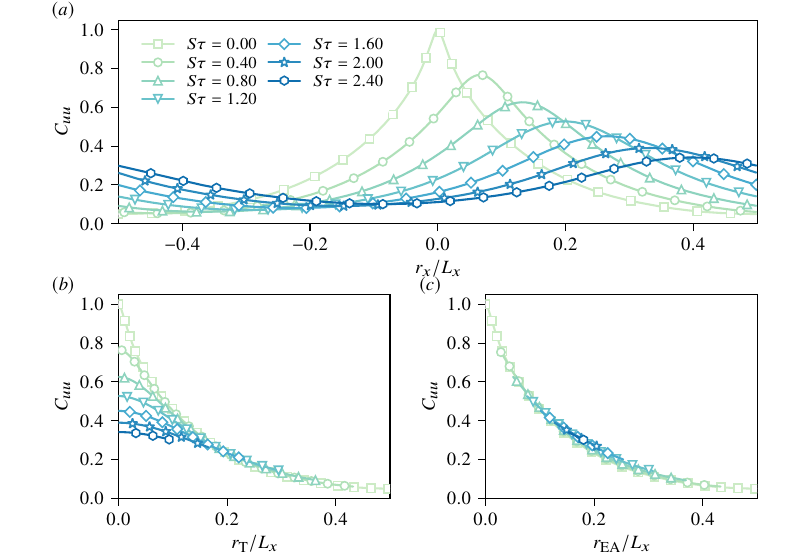}
\caption{
Streamwise velocity correlation $C_{uu}$ in SS-HST (R12500)
at $r_z=0$ and $y/L_y=0.25$ for different time delays, plotted against
(a) the laboratory-frame separation $r_x/L_x$,
(b) the Taylor separation $r_{\mathrm T}/L_x$,
and (c) the elliptic separation $r_{\mathrm{EA}}/L_x$.
Here $r_{\mathrm T}=r_x-Sy\tau$ and
$r_{\mathrm{EA}}=[(r_x-Sy\tau)^2+(V\tau)^2]^{1/2}$,
with $V/(SL_z)=0.1795$.
}
\label{fig:Ruu_rx_rT_rEA_y}
\end{figure}

We assess the EA by expressing the streamwise
correlation $C_{uu}$ in three separation coordinates using R12500,
as shown in figure~\ref{fig:Ruu_rx_rT_rEA_y}.
In the laboratory frame, the correlation curves shift
with increasing time lag owing to mean-shear advection.
The Taylor separation $r_{\mathrm T}=r_x-Sy\tau$
removes this advective displacement but does not collapse
the curves, revealing residual temporal decorrelation.
In contrast, the elliptic separation $r_{\mathrm{EA}}=[r_{\mathrm T}^2+(V\tau)^2]^{1/2}$ accounts for both effects and reveals an underlying space-time similarity through the collapse of the curves onto a common scaling form.

\begin{figure}
\centering
\paperfig[\linewidth]{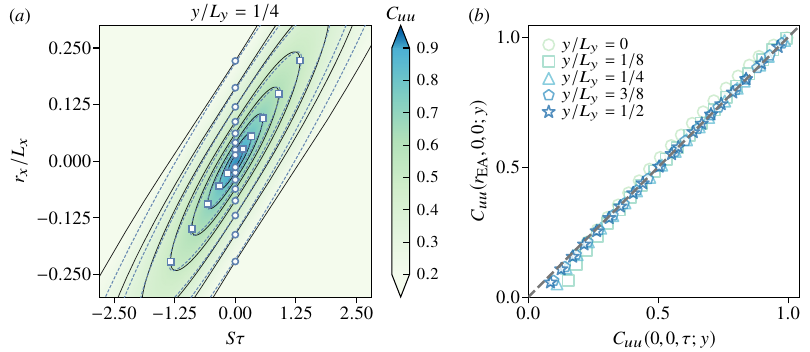}
\caption{
Elliptic approximation to the streamwise velocity
correlation in SS-HST (R12500).
(a) Space--time correlation contours at $y/L_y=1/4$:
DNS (colour shading and solid black contours) and
EA (dashed contours).
Open circles and squares mark the intersections
with $\tau=0$ and $r_x=Sy\tau$, respectively.
(b) Comparison of the temporal correlations
$C_{uu}(0,0,\tau;y)$ with their elliptically mapped
equal-time spatial counterparts
$C_{uu}(r_{\mathrm{EA}},0,0;y)$ at different
shear-normal positions.
The grey diagonal indicates equality.
The EA uses $V/(SL_z)=0.1795$.
}
\label{fig:uu_EA}
\end{figure}

\begin{figure}
\centering
\paperfig[\linewidth]{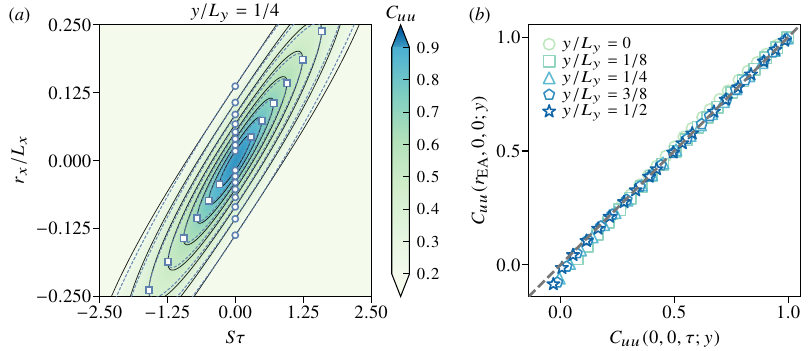}
\caption{
Elliptic approximation to the streamwise velocity
correlation in SS-HST (R2000).
(a) Space--time correlation contours at $y/L_y=1/4$:
DNS (colour shading and solid black contours) and
EA (dashed contours).
Open circles and squares mark the intersections
with $\tau=0$ and $r_x=Sy\tau$, respectively.
(b) Comparison of the temporal correlations
$C_{uu}(0,0,\tau;y)$ with their elliptically mapped
equal-time spatial counterparts
$C_{uu}(r_{\mathrm{EA}},0,0;y)$ at different
shear-normal positions.
The grey diagonal indicates equality.
The EA uses $V/(SL_z)=0.2488$.
}
\label{fig:uu_EA_l}
\end{figure}

The EA model captures the space--time correlation contours of $C_{uu}$ in SS-HST.
Figures~\ref{fig:uu_EA}(a) and \ref{fig:uu_EA_l}(a)
compare the predicted iso-correlation contours with the DNS
results for R12500 and R2000, respectively.
In both cases, the EA closely reproduces the DNS contours,
capturing both the shear-induced displacement and
the remaining temporal decorrelation. 
At zero streamwise separation,
\eqref{eq:EA_HST} reduces to
\begin{equation}
    C_{uu}(0,0,\tau;y)
    \simeq
    C_{uu}\!\left(r_{\mathrm{EA}},0,0;y\right),
    \label{eq:EA_temporal_spatial}
\end{equation}
where
$r_{\mathrm{EA}}=\sqrt{V^2+(Sy)^2}\,|\tau|$.
Figures~\ref{fig:uu_EA}(b) and \ref{fig:uu_EA_l}(b)
show that the elliptic mapping accurately captures
the temporal correlations at different shear-normal
positions for both cases.
These results support the separation of mean-shear
advection and remaining temporal decorrelation
underlying the EA.

\begin{figure}
\centering
\paperfig[\linewidth]{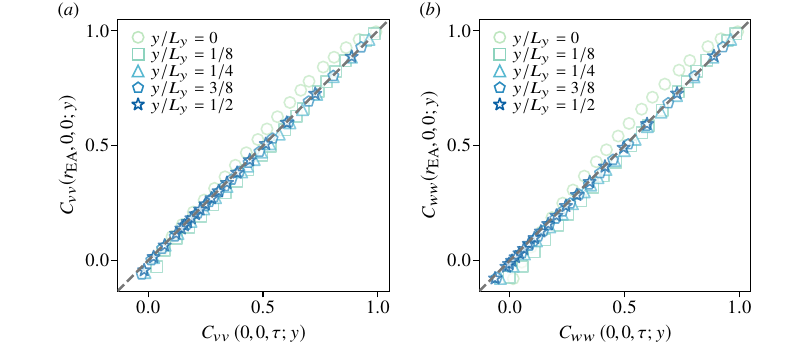}
\caption{
Elliptic approximation to the transverse velocity
correlations in SS-HST (R12500).
(a) Temporal correlation $C_{vv}(0,0,\tau;y)$
compared with its elliptically mapped equal-time spatial
counterpart $C_{vv}(r_{\mathrm{EA}},0,0;y)$,
using $V_v/(SL_z)=0.1291$.
(b) Corresponding comparison for $C_{ww}$,
using $V_w/(SL_z)=0.1250$.
Results are shown for different shear-normal positions,
indicated by different symbols.
The grey dashed lines indicate equality.
}
\label{fig:vw_EA}
\end{figure}

The EA also provides a useful approximation for the transverse velocity correlations, although systematic deviations become more pronounced near $y=0$. 
For $v$ and $w$, the effective decorrelation velocity $V$ is estimated by fitting $r_c^2=[V^2+(Sy)^2]\tau_c^2$ to the contour intercepts by least squares. For each iso-correlation contour of $C(r_x,0,\tau;y)$, $r_c$ is the streamwise separation at $\tau=0$ and $\tau_c$ is the time lag at $r_x=0$. For R12500, figure~\ref{fig:vw_EA} shows that the temporal correlations $C_{vv}$ and $C_{ww}$ generally agree with their elliptically mapped equal-time spatial counterparts, with larger departures from the line of equality near $y=0$.
The corresponding effective decorrelation velocities for R2000 and R12500 are summarised in the first and second rows of table~\ref{tab:mapping-velocities}, respectively. Their component dependence is consistent with anisotropy in HST.

\begin{table}
    \centering
    \small
    \setlength{\tabcolsep}{10pt}
    \renewcommand{\arraystretch}{1.1}
    \begin{tabular}{lccc}
        Case & $V_u/(SL_z)$ & $V_v/(SL_z)$ & $V_w/(SL_z)$ \\
        R2000  & 0.2488 & 0.1845 & 0.1911 \\
        R12500 & 0.1795 & 0.1291 & 0.1250 \\
    \end{tabular}
    \caption{Effective decorrelation velocities in the elliptic mapping for the streamwise,
    shear-normal and spanwise velocity components, respectively.
    All characteristic velocities are normalised by $SL_z$.}
    \label{tab:mapping-velocities}
\end{table}

\section{Temporal asymmetry of the
\texorpdfstring{$u$--$v$}{u-v} cross-correlation}
\label{sec:uv}

The $u$--$v$ cross-correlation provides a test of the applicability
of the symmetric elliptic mapping beyond velocity autocorrelations.
Temporal asymmetry has been associated with vortex--streak coupling
in turbulent shear flows~\citep{JachensEtAl2006}.
To distinguish deterministic mean advection from the remaining
temporal dynamics, we introduce $\xi=r_x-Sy\tau$ and define
\begin{equation}
    \widetilde C_{uv}(\xi,r_z,\tau;y)
    \equiv C_{uv}(\xi+Sy\tau,r_z,\tau;y).
\end{equation}
The exact shear--Galilean symmetry yields
$\widetilde C_{uv}(\xi,r_z,\tau;y)=C_{uv}(\xi,r_z,\tau;0)$,
demonstrating that the transformed correlation is independent of the
shear-normal reference position.

\begin{figure}
    \centering
    \includegraphics[width=\linewidth]{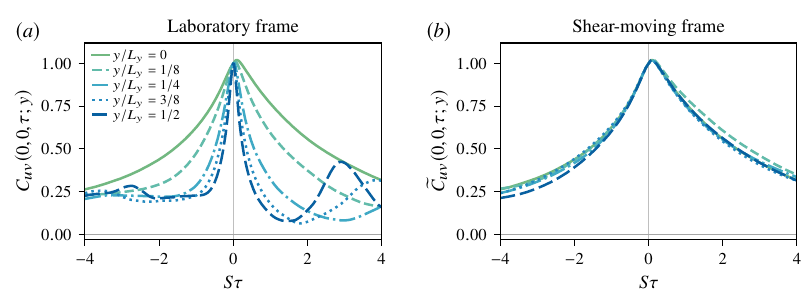}
    \caption{
    Temporal asymmetry of the $u$--$v$ cross-correlation
    in SS-HST (R12500):
    (a) laboratory-frame temporal cross-correlation
    $C_{uv}(0,0,\tau;y)$ and
    (b) moving-frame temporal cross-correlation
    $\widetilde C_{uv}(0,0,\tau;y)
    =C_{uv}(Sy\tau,0,\tau;y)$,
    evaluated along the mean-advection trajectory.
    Both are plotted against $S\tau$.
    Different colours and line styles indicate the
    shear-normal positions $y/L_y$.
    }
    \label{fig:uv_asymmetry}
\end{figure}

The temporal asymmetry persists after deterministic mean advection
is removed.
Figure~\ref{fig:uv_asymmetry} compares the temporal cross-correlations
at five shear-normal positions in the laboratory and moving
frames. The transformation substantially reduces the differences
between positions, but the correlations in figure~\ref{fig:uv_asymmetry}(b) remain
asymmetric about $\tau=0$. Mean advection alone therefore cannot
explain the observed asymmetry. 
Although the explicit shear-coupling terms in~\eqref{eq:correlation_evolution} differ in the evolution equations for $C_{uv}$ and $C_{vu}$, both equations also involve nonlinear, pressure and viscous contributions, whose respective roles remain unclear.

This persistent asymmetry identifies a limitation of the symmetric
elliptic mapping used for velocity autocorrelations.
Along the mean-advection trajectory, the elliptic separation reduces
to $r_{\mathrm{EA}}=V|\tau|$. A mapping based solely on this separation
is even in $\tau$ and cannot reproduce the asymmetric cross-correlation
in figure~\ref{fig:uv_asymmetry}(b). Describing the $u$--$v$
cross-correlation thus requires retaining the distinction between
the two temporal orderings of the velocity components.

\section{Conclusions}
\label{sec:conclusions}

We have investigated the space--time correlations of velocity
fluctuations in SS-HST using DNS, focusing on how mean shear
shapes their spatiotemporal structure.
Although equal-time spatial correlations are independent of
the shear-normal position, laboratory-frame two-time correlations
exhibit a pronounced position dependence.
We have verified an exact shear--Galilean mapping by DNS,
demonstrating that this dependence arises entirely from the
deterministic streamwise displacement $Sy\tau$ associated with
mean-shear advection.
In wavenumber--frequency space, this transformation manifests
as a shear-induced Doppler shift.
Thus, the apparent position dependence of temporal decorrelation
is a kinematic consequence of mean-shear advection and vanishes
in a reference frame moving with the local mean velocity.

In this local mean-flow frame, streamwise velocity autocorrelations
exhibit approximate space--time similarity consistent with
the random-sweeping hypothesis.
This similarity establishes a correspondence between residual
temporal decorrelation and equal-time spatial statistics,
providing a basis for applying the EA to SS-HST.
By incorporating both mean-shear advection and residual temporal
decorrelation into an effective separation, the EA captures
the principal features of all three velocity autocorrelations
at streamwise separations, although systematic deviations
remain for the transverse components near $y=0$.
The component-dependent effective decorrelation velocities
further reflect the anisotropic nature of temporal
decorrelation in homogeneous shear turbulence.

The streamwise--shear-normal ($u$--$v$) cross-correlation
retains temporal asymmetry under reversal of the time lag
in the local mean-flow frame.
This persistence demonstrates that the asymmetry cannot be
attributed solely to deterministic mean-shear advection,
but reflects the temporal ordering in the statistical coupling
between the two velocity components.
Consequently, models of intercomponent correlations must
account for this temporal asymmetry rather than relying
solely on symmetric space--time representations.

The present work reveals the distinct roles of mean-shear
advection, residual temporal decorrelation and intercomponent
temporal ordering in shaping space--time correlations in SS-HST.
These findings provide physical constraints for modelling
turbulent two-time statistics, highlighting the need to account
for both the space--time similarity of velocity autocorrelations
and the temporal asymmetry of intercomponent correlations.
They also provide a basis for developing improved models
capable of reproducing the spatiotemporal evolution of
turbulent shear flows.

\section*{Acknowledgements}

The authors gratefully acknowledge Profs. Alain Pumir and Haitao Xu
for providing reference DNS data of homogeneous shear turbulence
used to validate the present DNS solver.
L. Wang also thanks Prof. Ting Wu and Dr. Huixin Li for helpful
discussions.

\section*{Funding}
This work was supported by the National Natural Science Foundation
of China (NSFC) through the Excellence Research Group Program for
Multiscale Problems in Nonlinear Mechanics (Grant No. 12588201)
and Grant No. 12602344.

\section*{Declaration of AI-assisted writing}
During the preparation of this work, the authors used ChatGPT to improve the readability and language of the manuscript. The authors reviewed and revised all AI-assisted content and take full responsibility for the scientific content, interpretations and conclusions of the paper.

\section*{Declaration of interests.}
The authors report no conflict of interest.

\section*{Data availability statement.}
The data that support the findings of this study are available from the corresponding author upon reasonable request.
 


\appendix
\section{Derivation of the space--time correlation
evolution equations}
\label{app:evolution}

The evolution equations for the two-point, two-time
velocity correlations follow from the fluctuating
Navier--Stokes equations~\eqref{eq:flucteq} applied
at the second point. Consider
$\vec x^-=(x,y,z)$ and $\vec x^+=(x+r_x,y,z+r_z)$
at times $t$ and $t^+=t+\tau$, respectively.
We denote the velocity fluctuations and pressure by
$u_i^-=u_i(\vec x^-,t)$,
$u_j^+=u_j(\vec x^+,t^+)$ and
$p^+=p(\vec x^+,t^+)$, with
$(u_1,u_2,u_3)=(u,v,w)$.
The unnormalised two-time correlation is defined as
\begin{equation}
    \mathcal R_{ij}(r_x,r_z,\tau;y)
    \equiv \avg{u_i^-u_j^+}_{x,z,t},
\end{equation}
whereas $R_{ij}=\avg{u_i^-u_j^-}_{x,z,t}$
denotes the equal-time Reynolds stress.
In SS-HST, $R_{ij}$ is independent of time and
position. Differentiation with respect to the
time lag gives
\begin{equation}
    \partial_\tau\mathcal R_{ij}
    =\avg{u_i^-\partial_{t^+}u_j^+}_{x,z,t}.
\end{equation}

The fluctuating Navier--Stokes equation at the
second point reads
\begin{equation}
    \partial_{t^+}u_j^+
    =
    -Sy\partial_{x^+}u_j^+
    -S\delta_{j1}u_2^+
    -u_k^+\partial_k^+u_j^+
    -\partial_j^+p^+
    +\nu\nabla_+^2u_j^+,
    \label{eq:app_ns}
\end{equation}
where $\partial_k^+=\partial/\partial x_k^+$
and $\nabla_+^2$ act on the second-point fields,
and repeated $k$ implies summation.
At fixed $\vec x^-$, differentiation with respect
to $r_x$ is equivalent to differentiation with
respect to $x^+$, giving
\begin{equation}
    \avg{u_i^-\partial_{x^+}u_j^+}_{x,z,t}
    =\partial_{r_x}\mathcal R_{ij}.
\end{equation}
The mean-shear coupling similarly gives
$\avg{u_i^-u_2^+}_{x,z,t}=\mathcal R_{i2}$.
Substitution yields the exact evolution equation
\begin{equation}
    \left(\partial_\tau+Sy\partial_{r_x}\right)
    \mathcal R_{ij}
    +S\delta_{j1}\mathcal R_{i2}
    =T_{ij}+P_{ij}+D_{ij},
    \label{eq:app_R_evolution}
\end{equation}
where
\begin{equation}
    \begin{aligned}
        T_{ij}
        &=-\avg{u_i^-u_k^+\partial_k^+u_j^+}_{x,z,t},
        \\
        P_{ij}
        &=-\avg{u_i^-\partial_j^+p^+}_{x,z,t},
        \\
        D_{ij}
        &=\nu\avg{u_i^-\nabla_+^2u_j^+}_{x,z,t}
    \end{aligned}
\end{equation}
are the nonlinear, pressure and viscous contributions,
respectively. These spatial derivatives act on the
second-point fields before evaluation at zero
shear-normal separation and retain all three
coordinate directions.

For $R_{ij}\ne0$, the normalised correlation is
$C_{ij}=\mathcal R_{ij}/R_{ij}$, with no summation
over $i$ or $j$.
Using component subscripts $u$, $v$ and $w$
interchangeably with $1$, $2$ and $3$,
equation~\eqref{eq:app_R_evolution} gives the
following equations for $C_{uu}$, $C_{vv}$,
$C_{ww}$ and $C_{uv}$:
\begin{subequations}
\label{eq:app_final_evolution}
\begin{align}
    \left(\partial_\tau+Sy\partial_{r_x}\right)C_{uu}
    +S\frac{R_{uv}}{R_{uu}}C_{uv}
    &=
    \mathcal T_{uu}+\mathcal P_{uu}+\mathcal D_{uu},
    \\
    \left(\partial_\tau+Sy\partial_{r_x}\right)C_{vv}
    &=
    \mathcal T_{vv}+\mathcal P_{vv}+\mathcal D_{vv},
    \\
    \left(\partial_\tau+Sy\partial_{r_x}\right)C_{ww}
    &=
    \mathcal T_{ww}+\mathcal P_{ww}+\mathcal D_{ww},
    \\
    \left(\partial_\tau+Sy\partial_{r_x}\right)C_{uv}
    &=
    \mathcal T_{uv}+\mathcal P_{uv}+\mathcal D_{uv}.
\end{align}
\end{subequations}
Here,
$\mathcal T_{ij}=T_{ij}/R_{ij}$,
$\mathcal P_{ij}=P_{ij}/R_{ij}$ and
$\mathcal D_{ij}=D_{ij}/R_{ij}$
are the corresponding normalised contributions,
with no summation over $i$ or $j$.
The arguments $(r_x,r_z,\tau;y)$ have been omitted
for brevity.
These equations recover~\eqref{eq:correlation_evolution}.

\section{Wavenumber--frequency representation of
the shear--Galilean symmetry}
\label{app:spectrum}

The shear--Galilean symmetry in physical space
corresponds to a frequency translation in
wavenumber--frequency space. The exact relation
\eqref{eq:shear_reference} is
\begin{equation}
    C_{ij}(r_x,r_z,\tau;y)
    =
    C_{ij}(r_x-Sy\tau,r_z,\tau;0).
    \label{eq:app_shear_relation}
\end{equation}
Taking the streamwise Fourier transform
$\widehat C_{ij}(k_x,r_z,\tau;y)
=\int C_{ij}(r_x,r_z,\tau;y)
e^{-\mathrm{i}k_xr_x}\,\dd r_x$ and introducing $\xi=r_x-Sy\tau$, we obtain
\begin{equation}
\begin{aligned}
    \widehat C_{ij}(k_x,r_z,\tau;y)
    &=
    \int C_{ij}(\xi,r_z,\tau;0)
    e^{-\mathrm{i}k_x(\xi+Sy\tau)}
    \,\dd\xi\\
    &=
    e^{-\mathrm{i}k_xSy\tau}
    \widehat C_{ij}(k_x,r_z,\tau;0).
\end{aligned}
\label{eq:app_phase}
\end{equation}
Thus, mean-shear advection introduces a
time-dependent phase factor in Fourier space.

The frequency translation follows directly
from the temporal Fourier transform.
Using the convention
$\Phi_{ij}(k_x,k_z,\omega;y)
=\int\widehat C_{ij}(k_x,r_z,\tau;y)
e^{-\mathrm{i}k_zr_z+\mathrm{i}\omega\tau}
\,\dd r_z\,\dd\tau$,
substitution of \eqref{eq:app_phase} gives
\begin{equation}
\begin{aligned}
    \Phi_{ij}(k_x,k_z,\omega;y)
    &=
    \int \widehat C_{ij}(k_x,r_z,\tau;0)
    e^{-\mathrm{i}k_zr_z}
    e^{\mathrm{i}(\omega-k_xSy)\tau}
    \,\dd r_z\,\dd\tau\\
    &=
    \Phi_{ij}(k_x,k_z,\omega-k_xSy;0).
\end{aligned}
\label{eq:app_doppler}
\end{equation}
This recovers \eqref{eq:shear_doppler},
with the shear-induced Doppler shift
$\Delta\omega=k_xSy$.
The deterministic translation shifts
the frequency dependence without altering
the spectral shape at fixed $(k_x,k_z)$.
Consequently, any remaining spectral
broadening is contained in the
reference-plane spectrum.

\bibliography{main}
\bibliographystyle{jfm}
\end{document}